# Measurement-order dependence of spin-1/2 dephasing under Brownian noise in a single noise realization

Qirui He[*] and Ren-Bao Liu[†]

*Department of Physics, The Chinese University of Hong Kong, Shatin, New Territories, Hong Kong*

*Contact author: qiruihe@link.cuhk.edu.hk

†Contact author: rbliu@cuhk.edu.hk

**Abstract**

Non-stationary noises are widely encountered in both natural and engineered systems. In quantum systems, decoherence caused by such noises is difficult to characterize and control, due to the divergence of the noise spectra at the low-frequency limit. In this work, we focus on an important class of non-stationary noise, namely, Brownian noise, which arises from Brownian motion and has a power spectrum scaling as $1/f^2$. We numerically simulate the dephasing of a spin-1/2 subject to Brownian noise and investigate how the observed decoherence depends on the measurement protocol. Specifically, we compare two commonly adopted measurement protocols: (1) the block-by-time protocol, in which all $N$ shots at a given evolution time are performed consecutively, and (2) the interleaved-by-iteration protocol, in which each of $N$ iterations sweeps through all evolution times. For both protocols, we derive analytic expressions for the mean polarization and its variance, verify them by Monte Carlo sampling, and use them to construct pointwise 95% prediction bands whose coverage we check numerically. Our results show that the order and timing of repeated measurements can significantly influence the statistical properties of the observed dephasing, an effect that must be considered when noise parameters are inferred from a single noise realization.

## I. INTRODUCTION

Non-stationary fluctuations are widely observed in natural and engineered systems [1–8]. A prominent example is flicker ($1/f$) noise, which dominates low-frequency fluctuations in electronic devices and natural events [6, 8, 14]. The $1/f$ noise is also a dominant source of dephasing in solid-state qubits [6].

A broad class of non-stationary noises are those having a power spectrum $S(f) \propto 1/f^\beta$ with $\beta \geq 1$, for $f \to 0$. Such power-law noises have the total power diverging at low frequencies, so that they cannot be described by a stationary process with finite variance. A standard example is fractional Brownian motion, whose time-averaged spectrum scales as $1/f^\beta$ with $1 < \beta < 3$ and which is non-stationary, meaning that its statistical properties, such as the variance and the autocorrelation function, depend on both the absolute time and the time difference [15, 16, 36, 37]. Because such noise is dominated by slow fluctuations that are not averaged out over the duration of an experiment, the resulting decoherence is difficult to characterize and control [6]. Standard noise-spectroscopy protocols, for instance those based on dynamical decoupling and filter functions [38, 39, 47], are typically formulated for stationary noise and rely on averaging over many repetitions. Moreover, in a real-world setting, a given realization of non-stationary noise cannot be reset or replayed. Every averaged data point then comes from this single realization, and the order in which the repeated measurements are taken determines which part of the noise history each data point samples.

Slow, time-dependent fluctuations of qubit parameters, such as relaxation and dephasing times and qubit frequencies, are routinely observed in long-term and repeated measurements [40, 41, 48, 49]. Slowly fluctuating fields have also been estimated from sequences of measurements [42, 50–52], in Refs. [51, 52] by modeling the field as a Wiener process or by propagating its distribution with a Fokker–Planck equation. Dephasing by nonstationary Gaussian noise has been formulated in terms of a generalized noise spectral density and filter functions [53]. Closest to the present work, measurements on a GaAs quantum-dot qubit on time scales much shorter than the noise correlation time showed that several dephasing times emerge, depending on how the phase stability is extracted from the data [54].

In this work, we focus on an important class of non-stationary noise, namely, Brownian noise, which has a power spectrum scaling as $1/f^2$ [18]. Unlike the more enigmatic $1/f$ noise, whose microscopic origin is still debated [19–23], Brownian noise arises from well-understood microscopic processes involving random walks and diffusion dynamics, which makes it theoretically tractable. A physical realization is provided by a spin carried by a particle undergoing translational and rotational Brownian motion [32, 33]. Free translational diffusion with diffusion coefficient $D_x$ through a static, linear field gradient $G$ maps the random walk of the particle’s position onto a Brownian fluctuation of the spin’s Larmor frequency with $D = \gamma^2 G^2 D_x$, where $\gamma$ is the gyromagnetic ratio (provided that the motion is unconfined and the gradient is linear over the explored region), which corresponds to the model considered here. For systems with a quantization axis fixed relative to the particle, rotational diffusion can also modulate the orientation of that axis relative to the field and requires additional modeling [55].

We study the dephasing of a spin-1/2 subject to Brownian noise and ask how the choice of measurement protocol affects what is observed within a single noise realization. Specifically, we examine two commonly adopted measurement protocols: (1) the block-by-time protocol, in which all $N$ shots at a given evolution time are performed consecutively before moving on to the next evolution time, and (2) the interleaved-by-iteration protocol, in which each of $N$ iterations sweeps through all evolution times. Although both protocols collect the same number of shots at the same set of evolution times, they sample different segments of the noise trajectory and can therefore produce markedly different dephasing curves. For protocol 1, a heuristic estimate gives the scale of the resulting oscillations. For both protocols, we derive closed-form expressions for the mean and variance of the measured polarization, verify them by Monte Carlo sampling, and use them to construct pointwise 95% prediction bands, which quantify the spread of outcomes expected at each evolution time in a single run; we determine their actual coverage numerically.

The remainder of this paper is organized as follows. Section II reviews power-law noise spectra, clarifies the notion of non-stationarity, and connects a discrete random walk to Brownian motion with a $1/f^2$ spectrum. Section III introduces the spin-1/2 dephasing model, defines the two measurement protocols, and describes the numerical simulation protocol. Section IV presents the protocol-dependent decoherence, including a heuristic estimate for protocol 1, closed-form expressions for the mean and variance, their numerical validation, and pointwise 95% prediction bands. Section V discusses the implications for experimental design, as well as limitations and possible extensions, and Section VI concludes our study. Derivations and additional numerical checks are collected in the Appendices.

# II. THEORY

## A. Power-law noise and non-stationarity

If a stationary process had a spectrum $S(f) \propto 1/f^{\beta}$ with $\beta \geq 1$ down to $f \to 0$, its total power $\int S(f)\, df$, i.e., its variance, would diverge. A $1/f^{\beta}$ spectrum with $\beta \geq 1$ therefore describes, unless the spectrum flattens below a low-frequency cutoff set by an intrinsic slowest time scale of the system, a non-stationary process. A finite observation window is not such a cutoff: it limits which slow fluctuations can be resolved, so that statistical properties estimated from a finite record, including the periodogram, depend on the observation time, but it does not make the underlying process stationary. Non-stationarity in the strict sense means that the autocorrelation function depends on the absolute times $t$ and $s$ and not only on $t - s$. Fractional Brownian motion with Hurst exponent $0 < H < 1$ is non-stationary in this sense; its time-averaged (Wigner–Ville) spectrum scales as $1/f^{2H+1}$, i.e., $1 < \beta < 3$ [36, 37]. This spectrum must be distinguished from the periodogram of a single trajectory of finite duration $T$, which for $H > 1/2$ scales as $T^{2H-1}/f^2$ and therefore depends on the observation time [56]. For Brownian motion $B(t)$ ($H = 1/2$, $\beta = 2$) with diffusion coefficient $D$ (Sec. II B), the autocorrelation function is $\langle B(t)B(s) \rangle = 2D\min(t, s)$.

### B. From random walk to Brownian motion

Brownian motion models the random displacement produced by many microscopic collisions and serves as the canonical integrated white-noise process [31]. To simulate Brownian noise in discrete time, one can use a one-dimensional random walk with time step $\Delta t$,

$$X_{k+1} = X_k + \xi_k, \quad \mathbb{P}(\xi_k = +a) = \mathbb{P}(\xi_k = -a) = 1/2, \tag{1}$$

where $a > 0$ is the step size. After $n$ steps (i.e., at time $t = n\Delta t$),

$$\mathbb{E}[X_n] = 0, \quad \mathrm{Var}[X_n] = na^2 = \frac{a^2}{\Delta t}t, \tag{2}$$

which defines the physical diffusion rate $D$ through $\mathrm{Var}[X(t)] = 2Dt$, i.e., $D = a^2/(2\Delta t)$. In the continuum limit ($\Delta t \to 0$ and $a \to 0$ with $D$ fixed), this construction converges to Brownian motion [31], whose time-averaged power spectrum scales as $1/f^2$ [18]. Note that the amplitude distribution of Brownian noise is Gaussian.

## III. METHODS

### A. Physical Setup

We consider a single spin-$1/2$ subject to a longitudinal magnetic field $B_z(t') = B_0 + \delta B(t')$. The field consists of a static part $B_0$ and a slowly varying fluctuation $\delta B(t')$ that follows a random walk; in the continuum limit, $\delta B(t')$ becomes Brownian noise. Working in the rotating frame at the Larmor frequency $\omega_0 = \gamma B_0$, where $\gamma$ is the gyromagnetic ratio, removes the static field; we therefore set $B_0 = 0$ hereafter. The Hamiltonian at absolute (laboratory) time $t'$ is purely dephasing ($\hbar$ set as unity),

$$H(t') = \frac{\gamma}{2}\,\delta B(t')\,\sigma_z \;=\; \frac{1}{2}\,\delta\omega(t')\,\sigma_z, \tag{3}$$

with $\delta\omega(t') = \gamma\,\delta B(t')$. A spin prepared along the $x$ axis precesses in the $x$–$y$ plane and accumulates a random phase. Throughout, we characterize the noise by the diffusion coefficient $D$ of the frequency fluctuation, $\langle \delta\omega(t')^2 \rangle = 2Dt'$ with $\delta\omega(0) = 0$. The condition $\delta\omega(0) = 0$ assumes that the detuning at the start of the run is known and compensated, e.g., by calibrating the Larmor frequency; an unknown initial detuning with variance $v_0$ would multiply every expected polarization by $\exp(-v_0 t^2/2)$, and a Brownian history of duration $t_{\text{age}}$ before the run corresponds to $v_0 = 2Dt_{\text{age}}$.

Each shot is simulated as follows: (i) we prepare the spin along $+x$, (ii) let it freely precess for an evolution time $t$, (iii) measure $\sigma_x$ projectively, which yields an outcome $\pm 1$ with conditional mean $\cos\phi_m(t)$, the expectation value of $\sigma_x$ for the accumulated phase $\phi_m(t)$ defined in Eq. (4) below, and (iv) reinitialize the spin along $+x$. For any chosen evolution time $t$, we repeat this shot $N$ times and report the sample average $\langle\sigma_x\rangle(t)$. The closed-form results of Sec. IV C and Appendix A are derived for cosine-valued shots, i.e., without quantum projection noise; the additional projection-noise term is given in Appendix C and included in the prediction bands of Figs. 4 and 5. Readout and re-initialization are taken to be instantaneous and ideal, so that consecutive shots follow each other without dead time.

While the spin is reinitialized before every shot, the environmental magnetic field is initialized only once, at the beginning of the run, and is not reset between shots. Let $t'$ denote the absolute laboratory time that parameterizes this single noise trajectory $\delta B(t')$. If the $m$-th shot starts at time $t'_m$ and lasts for a duration $t$, the accumulated phase is

$$\phi_m(t) = \int_{t'_m}^{t'_m+t} \delta\omega(s)\, ds. \tag{4}$$

This distinction between the evolution time $t$ (the duration of each measurement window) and the absolute time $t'$ (the global clock along a single noise realization) will be used throughout.

## B. Simulation

We simulate the Brownian noise by an accumulated random walk whose time step $\Delta t$ is much smaller than the evolution-time step $\tau$. Thus, following the central limit theorem, the accumulated random walk approaches a Brownian motion with Gaussian distribution of magnitude (see Fig. 1 for an example of the trajectory). The diffusion rate $D$ of the noise, the evolution-time step $\tau$, the number of repeated shots $N$, and the number of evolution times $M$ are listed in Table I. Quantum measurements are simulated according to the protocols introduced in Sec. III C. Because a finite-step random walk is not exactly Gaussian, the closed-form results of Sec. IV C and Appendix A refer to continuum Brownian noise; Appendix C shows that, for $\Delta t \leq \tau$, the random walk reproduces them within the Monte Carlo uncertainty.

## C. Measurement protocols

We examine two common measurement protocols. Since the output of a single quantum measurement is random, each evolution time $t_k = k\tau$ (with $k = 1, \ldots, M$) is measured $N$ times, and the results are averaged. Here $\tau$ is the evolution-time step, and the evolution times range from $\tau$ to $M\tau$.

### *1. Protocol 1: block-by-time*

In the first protocol (see Fig. 1 for the illustration), we fix the evolution time (e.g., $t_k$) and collect all $N$ shots before moving to the next evolution time $t_{k+1}$. For a given time $t_k = k\tau$, we prepare the spin along $x$, let it evolve for $t_k$, measure the $x$ component, and reinitialize along $x$. We repeat this procedure $N$ times at the same $t_k$ and take the average as the value at $t_k$. We then increase the evolution time to $t_{k+1}$ and repeat the same steps, continuing until we reach $M\tau$.

### *2. Protocol 2: interleaved-by-iteration*

In the second protocol (see Fig. 1 for illustration), we interleave the evolution times across repetitions. In each iteration, we go through all evolution times in order: prepare the spin along $x$, evolve for $t_1 = \tau$, measure and reinitialize; then evolve for $t_2 = 2\tau$; and so on up to $t_M = M\tau$. We repeat this full cycle $N$ times. After $N$ cycles, we average the $N$ outcomes obtained at each $t_k$.

Both protocols produce $N$ measurements for each $t_k$ (for $k = 1, 2, \ldots, M$) and differ only in the order of data collection.

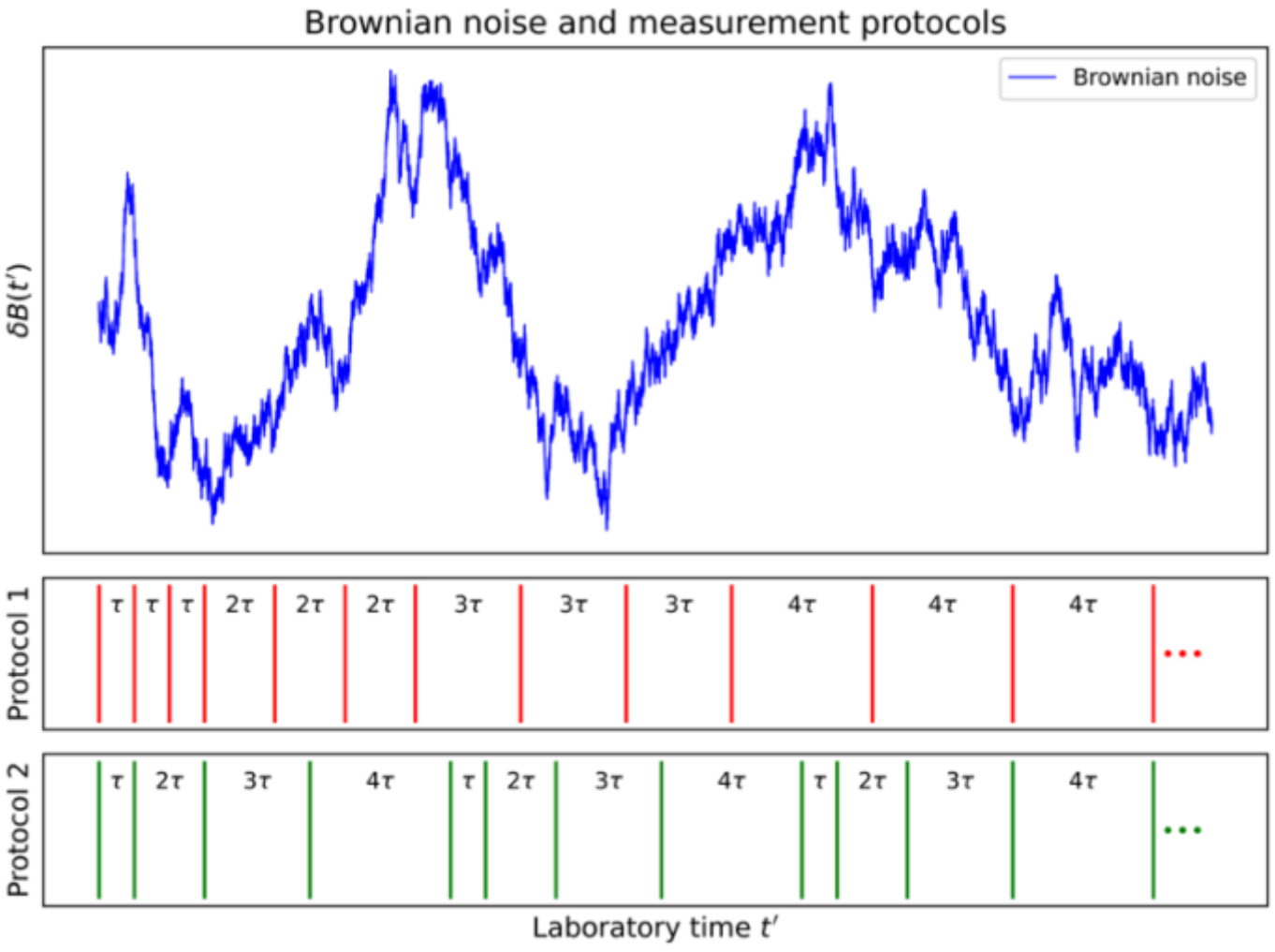

FIG. 1. Example of a single Brownian noise trajectory and schematics of the two measurement protocols. Top: the field fluctuation $\delta B(t')$ versus laboratory time $t'$. Middle: protocol 1 (block-by-time), in which the $N$ shots at each evolution time are taken back to back ($\tau, \dots, \tau, 2\tau, \dots, 2\tau, \dots$). Bottom: protocol 2 (interleaved-by-iteration), in which each iteration sweeps through $\tau, 2\tau, \dots, M\tau$. For clarity, $N = 3$ and $M = 4$ are shown.

# IV. RESULTS AND ANALYSIS

## A. Dephasing under the two measurement protocols

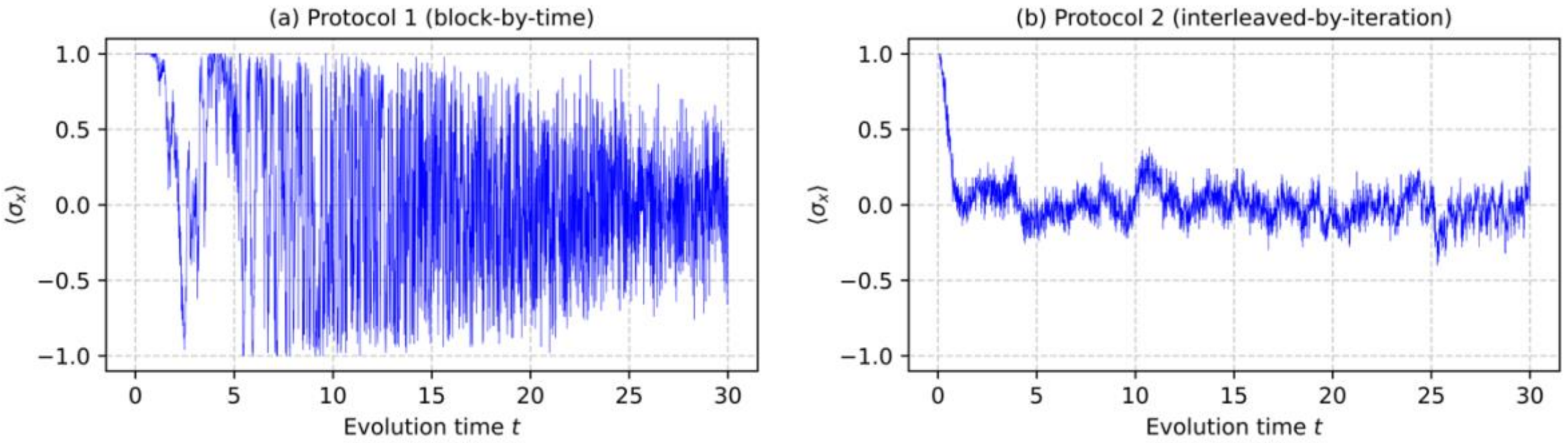

FIG. 2. Observed dephasing $\langle \sigma_x \rangle$ versus evolution time under Brownian noise, for a single noise realization: (a) protocol 1 (block-by-time); (b) protocol 2 (interleaved-by-iteration). Both panels use the same set of evolution times and number of shots, $N = 100$ and $M = 3000$.

As shown in Fig. 2, the two measurement protocols lead to different dephasing curves under Brownian noise (which would be the same, up to statistical uncertainty, for stationary noise). For protocol 1 [Fig. 2(a)], the transverse spin polarization $\langle \sigma_x \rangle$ first shows a rapid drop with only small fluctuations. At longer evolution times, it oscillates faster and faster, while the amplitude of these oscillations (the envelope) slowly decreases. This is because all the $N$ shots at the same $t_k$ are taken consecutively, so each $t_k$ is tied to a short laboratory-time window with a nearly fixed field offset. As $t$ increases, even small offsets accumulate to larger phases, and the average at each $t_k$ tends to follow the slow drift, leading to strong variability across $t_k$.

For protocol 2 [Fig. 2(b)], the initial decay is even steeper. At longer times, the measured polarization is already close to zero and only fluctuates weakly around it. Here, the $N$ shots for each $t_k$ are spread over the whole run, one per sweep, so that they start at very different times (“noise ages”) and see very different values of the drift. Interleaving does not filter out the drift; rather, once the drift phases of different shots differ significantly, the average is small, with fluctuations of order $N^{-1/2}$ for projective readout and $(2N)^{-1/2}$ for cosine-valued shots. In short, in protocol 1 the shots at a given $t_k$ share nearly the same drift, so that the block average follows the time-local drift and wanders strongly at long times, whereas in protocol 2 they sample the drift at many different times, so that the average approaches zero faster and fluctuates less.

The two protocols also differ in how the averages at neighboring evolution times are correlated. In protocol 1, the $N$ shots at a given $t_k$ sample nearly the same field offset and are therefore strongly correlated with one another, whereas the blocks for $t_k$ and $t_{k+1}$ sample different, although adjacent, segments of the trajectory. Since the drift phase of a block scales as $k\tau\,\delta\omega(t')$, the block average changes rapidly with $k$, which produces the fast oscillation of the measured polarization. In protocol 2, the shots at $t_k$ and $t_{k+1}$ within each iteration are taken back to back and experience nearly the same field: the extra evolution time $\tau$ adds a drift phase of about $\tau(2Dt')^{1/2}$, at most $\approx 0.07$ for the parameters of Table I, and the field fluctuation during one shot adds a phase difference with variance $\approx 4Dt_k^3/3 \leq 0.18$. The averages at neighboring evolution times are therefore strongly correlated, and, apart from projection noise, $\langle\sigma_x\rangle_k$ evolves smoothly with $k$.

These differences arise from the long-time correlations of the non-stationary Brownian field: the sampling order changes which parts of the drift are captured in each average. For stationary noise, the expected polarization at each $t_k$ would be the same for both protocols, because the statistics of a shot would not depend on when it is taken; only the fluctuations about this mean would still depend on the order if the noise correlation time is long compared with the time between shots. For Brownian noise, by contrast, a shot of duration $t_k$ that starts at time $a$ accumulates a phase with variance $2D(at_k^2 + t_k^3/3)$ [Eq. (A2)], so that even the expected polarization depends on the measurement order.

Three dimensionless combinations control the regimes discussed below: $Dt_k^3$, which sets the phase variance accumulated within a single shot; $NDt_k^3$, which measures how much the drift changes across one block of protocol 1 and sets the effective number of independent shots in that block; and $DLt_k^2$, with $L = \tau M(M+1)/2$ the duration of one sweep, which sets the drift phase acquired between consecutive sweeps of protocol 2. For the parameters of Table I and $t_k \leq 30$, $Dt_k^3 \leq 0.14$, whereas $NDt_k^3$ and $DLt_k^2$ exceed unity for $t_k \gtrsim 13$ and $t_k \gtrsim 2.1$, respectively.

## B. Heuristic estimate for protocol 1

We now give a heuristic estimate of the characteristic oscillation phase of the dephasing curve observed in protocol 1. It is not a controlled approximation either to the mean polarization $\mu_k$ (Sec. IV C) or to the curve of a particular realization, but it shows how the scale of the oscillations depends on $D$, $N$, and $\tau$. The core idea is to treat the $N$ repeated measurements at a fixed evolution time $t_k = k\tau$ as sampling a single block of the noise trajectory.

We divide the time series into blocks according to the evolution time duration. Specifically, the first block covers $[0, N\tau]$, corresponding to the $N$ measurements with the evolution time being $\tau$; the second block covers $[N\tau, 3N\tau]$, corresponding to the measurements with the evolution time being $2\tau$, and so on. In general, the $k$-th block spans $[t'_{k-1}, t'_k]$ with $t'_k = 1/2\, k(k+1)\, N\tau$. Within each block, we further divide the series into $N$ short pieces of evolution duration $k\tau$.

Hereafter in this subsection, $\langle \cdot \rangle$ denotes an average over the $N$ pieces of one block within a single realization. For the $k$-th block, we assume that every small piece has approximately the same average drift as the piece at the middle of that block, and we denote the corresponding drift phase by $\theta_k$. If the drift phase $\theta_k$ itself fluctuates only weakly within the block, we can replace it by its average value $\langle \theta_k \rangle$. We model the accumulated phase for the $i$-th piece ($i = 1, \ldots, N$) in the $k$-th block as $\Theta_{i,k} = \theta_k + \phi_{i,k}$, where the term $\phi_{i,k}$ is the stochastic fluctuation of the phase about this drift for the $i$-th piece. When the phase fluctuation within each piece is small, $\langle \phi_k^2 \rangle \ll 1$, and the spread of the drift phase across the block is small, $\delta\theta_k \ll 1$ (note that $\theta_k$ itself need not be small), we may treat $\theta_k$ and $\phi_k$ as effectively independent, use $\langle \sin \phi_k \rangle = 0$, and approximate the measured signal by

$$
\begin{aligned}
\langle \sigma_x(t) \rangle_k &= \langle \cos(\theta_k + \phi_k) \rangle \\
&\approx \cos\langle \theta_k \rangle \langle \cos \phi_k \rangle \\
&= \cos\langle \theta_k \rangle \exp(-1/2 \langle \phi_k^2 \rangle).
\end{aligned}
\tag{5}
$$

For integrated Brownian noise we use $\langle \phi_k^2 \rangle = \frac{2D}{3} t^3$ (see Appendix A 1), which gives

$$
\langle \cos \phi_k \rangle = \exp\left(-\frac{D}{3} t^3\right). \tag{6}
$$

To estimate the blockwise drift, we evaluate it at the midpoint of the $k$-th block. The midpoint time is

$$
t' = \frac{k^2}{2} N\tau. \tag{7}
$$

Approximating the drift by its mean magnitude (its sign is irrelevant because the cosine is even), $\mathbb{E}|\delta\omega(t')| = 2\sqrt{Dt'/\pi}$ for a Gaussian variable with variance $2Dt'$, we obtain the average drift angle:

$$
\langle \theta_k \rangle = k\tau \cdot 2\sqrt{\frac{Dt'}{\pi}}. \tag{8}
$$

Substituting Eq. (7) and identifying the evolution time $t$ with $k\tau$, the cosine of the average drift angle is approximately

$$\cos\langle\theta_k\rangle \approx \cos\left(\sqrt{\frac{2DN}{\pi\tau}}\, t^2\right). \tag{9}$$

Combining the drift and fluctuation contributions, we obtain the heuristic form:

$$\langle\sigma_x(t)\rangle \approx \cos\left(\sqrt{\frac{2DN}{\pi\tau}}\, t^2\right) \exp\left(-\frac{D}{3}\, t^3\right). \tag{10}$$

This estimate requires the phase variance within each piece to remain small, $(2D/3)t^3 \ll 1$, and the drift to be nearly constant across each block. Over the plotted range of Fig. 3, $(2D/3)t^3 \leq 0.36$ (0.72 in panel (d)), so the first condition is at most moderately violated. The second condition is more restrictive: the block length $Nk\tau = Nt$ grows with $t$, and the mean-square spread of the drift phase across a block, $t^2(Nt)^{-1}\int_0^{Nt} \mathbb{E}\left\{\left[\delta\omega(A_k + s) - \overline{\delta\omega}_k\right]^2\right\} ds = NDt^3/3$, where $A_k = N\tau k(k-1)/2$ is the start of the block and $\overline{\delta\omega}_k$ the drift averaged over it, exceeds $\langle\phi_k^2\rangle$ by a factor $N/2$ and reaches unity at $t \approx (3/ND)^{1/3}$, which is $t \approx 11$–$23$ for the parameters of Fig. 3. In addition, Eq. (8) replaces the random drift of the given realization by its mean magnitude, so that Eq. (10) cannot reproduce the phase of the oscillations in a particular realization. For comparison, the exact conditional mean of the block average, given the drift $b = \delta\omega(A_k)$ at the start of the block, is $\mathbb{E}[\langle\sigma_x\rangle_k \mid b] = \cos(bt)\, e^{-Dt^3/3}\left(1 - e^{-NDt^3}\right)/\left[N\left(1 - e^{-Dt^3}\right)\right]$; it contains the oscillation $\cos(bt)$, with $b$ performing a random walk from block to block, and an $N$-dependent loss of contrast that Eq. (10) misses. Equation (10) should therefore be read only as an estimate of the typical oscillation phase, $t^2(2DN/\pi\tau)^{1/2}$; it is neither a fit nor a prediction of the envelope.

Within this estimate, the oscillation phase depends on the noise and measurement parameters only through the combination $DN/\tau$: a larger $D$, a larger $N$, or a smaller $\tau$ makes the drift phase grow faster with $t$ and therefore produces faster oscillations, consistent with Figs. 3(a)–3(d). The factor $\exp(-Dt^3/3)$, in contrast, stays above $0.83$ (0.70 in panel (d)) over the plotted range of Fig. 3 and does not describe the loss of contrast seen in the simulations; this loss is governed by the spread of the drift within a block [the $N$-dependent factor of the conditional mean above] and is quantified by the prediction band of Sec. IV C.

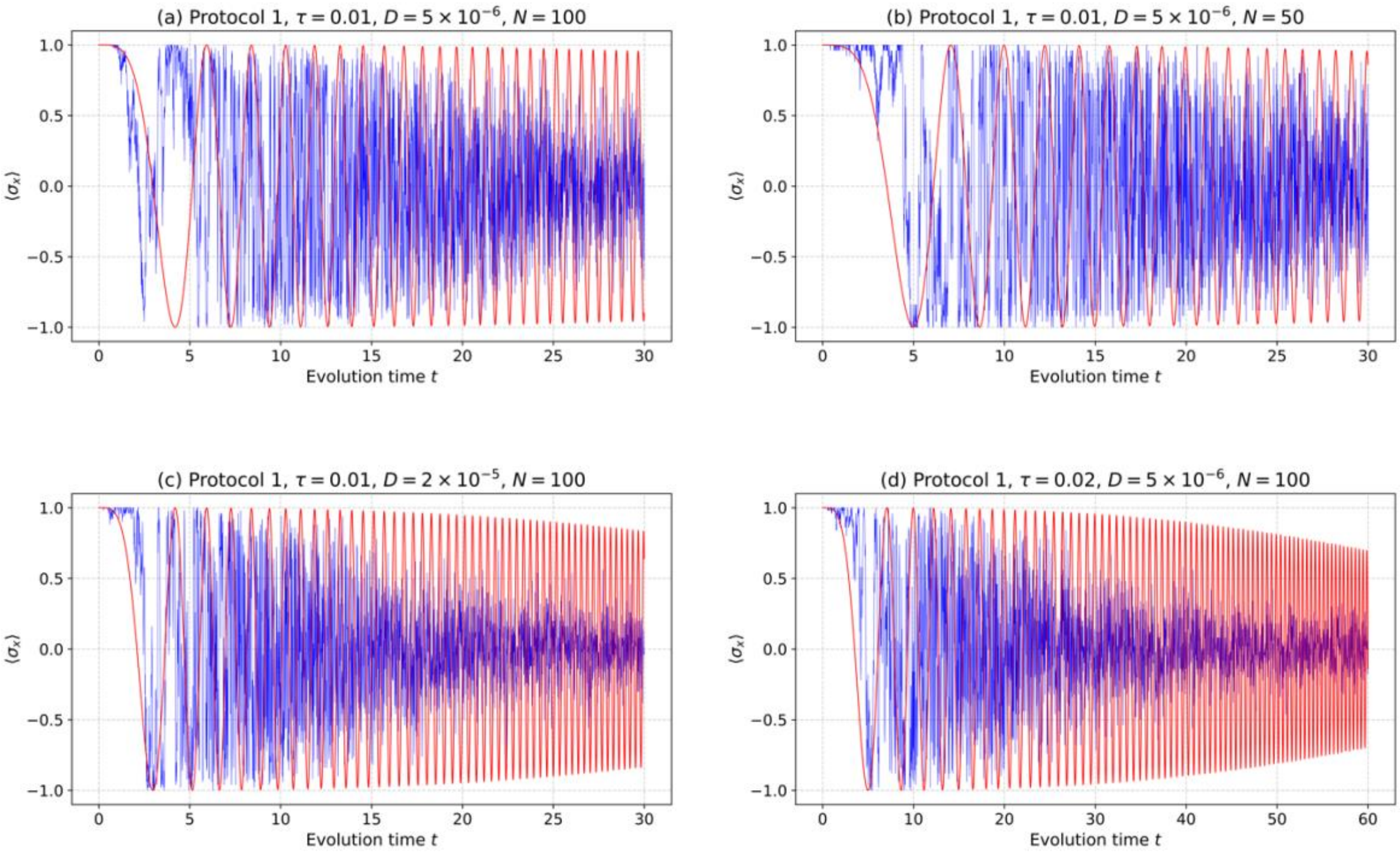

FIG. 3. Simulated dephasing under protocol 1 (blue) for different parameters, compared with the heuristic form of Eq. (10) (red), which indicates the scale of the oscillation phase but is neither a fit nor a prediction of the envelope. Parameters are:

(a) $D = 5 \times 10^{-6}, \tau = 0.01, N = 100, M = 3000.$
(b) $D = 5 \times 10^{-6}, \tau = 0.01, N = 50, M = 3000.$
(c) $D = 2 \times 10^{-5}, \tau = 0.01, N = 100, M = 3000.$
(d) $D = 5 \times 10^{-6}, \tau = 0.02, N = 100, M = 3000.$

The oscillation frequency of the measured polarization increases as $\tau$ decreases. Within the estimate above, this follows from Eq. (7): at a fixed evolution time $t$, a smaller $\tau$ corresponds to a larger $k = t/\tau$, so the corresponding block lies later in the run, $t' = Nt^2/2\tau$, where the accumulated drift, whose typical magnitude grows as $\sqrt{t'}$, is larger. The coherence time scale, however, also depends on $\tau$, although the factor $\exp(-Dt^3/3)$ in Eq. (10) does not. For $NDt^3 \ll 1$, the exact mean polarization of Appendix A reduces to $\mu_k \approx \exp[-DNt^4/(2\tau) + Dt^3/6]$, which decays on the time scale $(2\tau/DN)^{1/4}$ ($\approx 2.5$ for the parameters of Table I); beyond this time, the sign of the oscillation in a single realization is effectively random. A smaller $\tau$ therefore shortens this time scale as well as speeding up the oscillations. These features are shown in Figs. 3(a) and 3(d).

The oscillation frequency also grows with $N$. Increasing $N$ has the same effect as decreasing $\tau$, since only the ratio $N/\tau$ enters the oscillatory factor of Eq. (10): a larger $N$ places each block later in the run, where the drift is larger. In the simulations, we also see a faster decay of the envelope when $N$ is larger. This faster decay is not captured by Eq. (10), whose envelope is independent of $N$. It is consistent with the estimate given above: the spread of the drift phase across a block, approximately $NDt^3/3$, grows with $N$, so that the assumption of a nearly constant drift within each block breaks down at shorter evolution times. Figures 3(a) and 3(b) illustrate both the higher oscillation rate and the steeper decay for larger $N$.

In the following subsection, we derive closed-form expressions for the mean and variance of the measured polarization under both measurement protocols, which are exact for continuum Brownian noise and hold over the full range of evolution times.

## C. Mean, variance, and prediction bands

For both measurement protocols, the measured dephasing $\langle\sigma_x\rangle_k$ is a random variable. We calculate both the expectation $\mathbb{E}[\langle\sigma_x\rangle_k]$ and the variance $\mathrm{Var}(\langle\sigma_x\rangle_k)$ for each protocol, with closed-form expressions given in Appendices A 2 and A 3 for protocol 1 and protocol 2, respectively; they are exact for continuum Gaussian Brownian noise and cosine-valued shots. Treating the distribution of $\langle\sigma_x\rangle_k$ as approximately Gaussian, we characterize the measurement outcomes of each protocol by the pointwise $95\%$ prediction band for the normalized spin polarization $\langle\sigma_x\rangle_k$:

$$\langle\sigma_x\rangle_k \in [\max(\mu_k - 1.96\sigma_k, -1), \min(\mu_k + 1.96\sigma_k, 1)],$$

where $\mu_k = \mathbb{E}[\langle\sigma_x\rangle_k]$ is the mean polarization and $\sigma_k^2 = \mathrm{Var}(\langle\sigma_x\rangle_k)$ is its variance. The band is pointwise: at each fixed $t_k$, the measured $\langle\sigma_x\rangle_k$ is expected to fall inside it with probability close to 95% (the actual coverage is examined below). It is not a simultaneous band for a whole curve; because the averages at different $t_k$ in a single record are correlated, the fraction of points of one record that lie inside the band can differ from 95%.

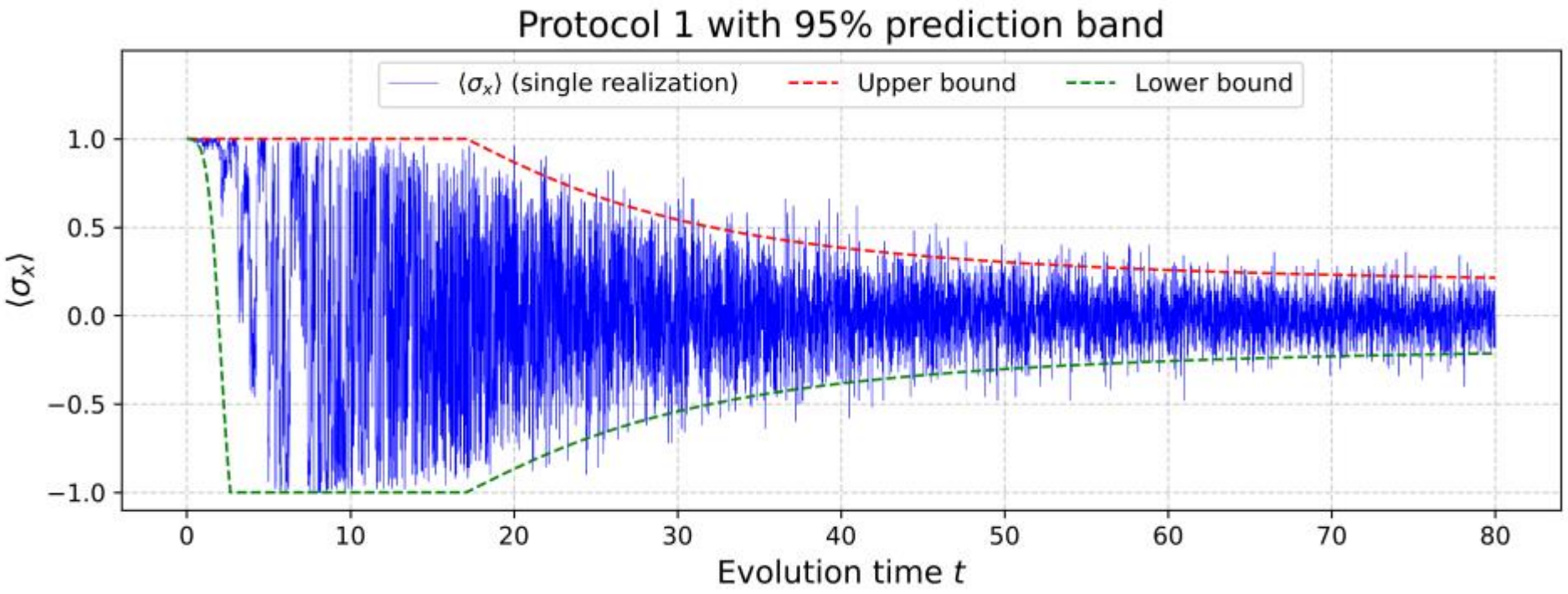

FIG. 4. Simulated dephasing $\langle\sigma_x\rangle_k$ versus evolution time $t_k = k\tau$ under measurement protocol 1 for a single noise realization (blue). The red and green dashed lines mark the upper and lower bounds, respectively, of the pointwise $95\%$ prediction band, $\mu_k \pm 1.96\sigma_k$. Parameters as in Table I, except $M = 8000$, i.e., evolution times up to $t = 80$; for protocol 1, the statistics at a given $t_k$ do not depend on $M$. Shots are read out projectively ($\pm 1$), and the band includes the projection-noise term of Appendix C.

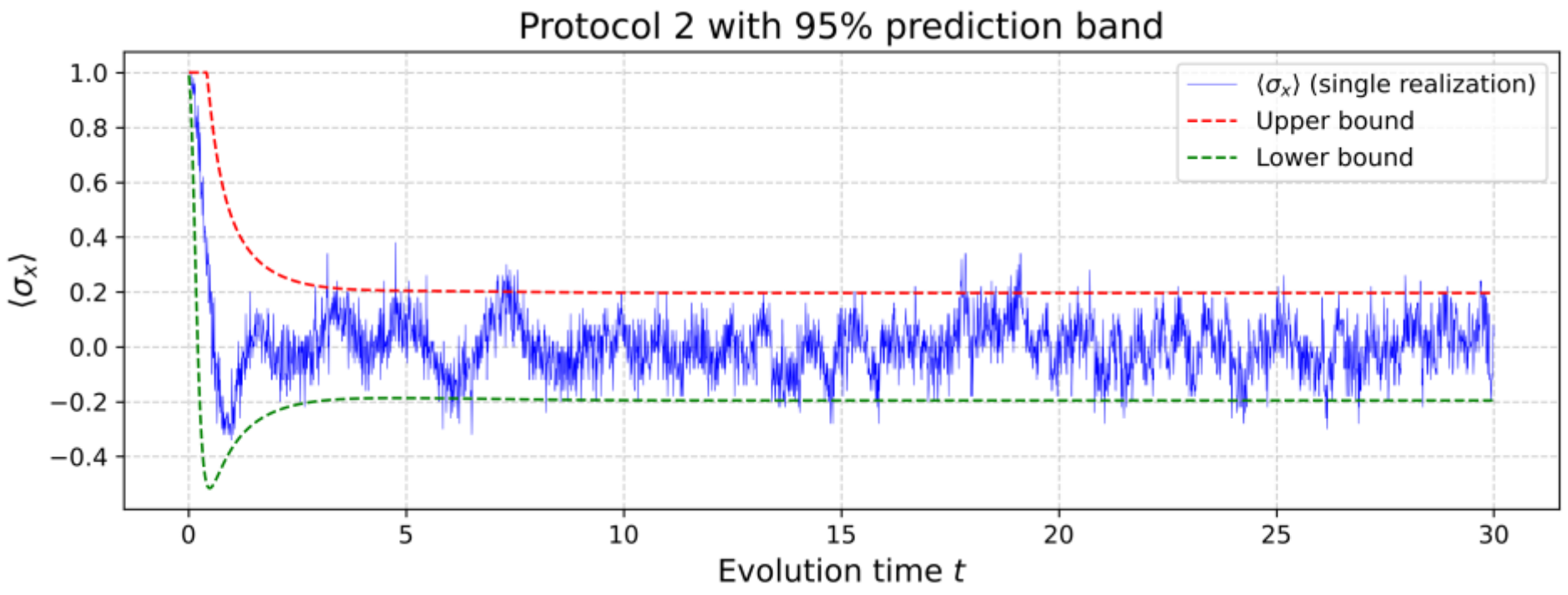

FIG. 5. Simulated dephasing $\langle\sigma_x\rangle_k$ versus evolution time $t_k = k\tau$ under measurement protocol 2 for a single noise realization (blue). The red and green dashed lines mark the upper and lower bounds, respectively, of the pointwise 95% prediction band, $\mu_k \pm 1.96\sigma_k$. Parameters as in Table I. Shots are read out projectively (±1), and the band includes the projection-noise term of Appendix C.

Figures 4 (protocol 1) and 5 (protocol 2) present the temporal evolution of the 95% prediction band for the two measurement protocols under the simulation parameters listed in Table I (with $M = 8000$ in Fig. 4). With projective $\pm 1$ readout, which is used in Figs. 4 and 5, $\mu_k$ is unchanged and the variance acquires an additional term (Appendix C), which is included in these bands; Fig. 7 compares the bands with and without this term.

The expressions for $\mu_k$ and $\sigma_k^2$ are exact for continuum Gaussian Brownian noise; only the interpretation of $\mu_k \pm 1.96\sigma_k$ as an approximately 95% band relies on $\langle\sigma_x\rangle_k$ being approximately Gaussian. By Eqs. (A2) and (A3), two shots of duration $t_k$ whose start times differ by $\Delta \geq t_k$ have a phase difference with variance $2Dt_k^2(\Delta - t_k/3)$. In protocol 1, adjacent shots ($\Delta = t_k$) therefore decorrelate only when $Dt_k^3 \gtrsim 1$; the cosine terms of one block are correlated over about $1/(Dt_k^3)$ consecutive shots, so that the effective number of independent shots per block is about $NDt_k^3$, and a central-limit argument requires $NDt_k^3 \gg 1$. In addition, $\cos\phi$ is bounded by 1, and the distribution of $\langle\sigma_x\rangle_k$ is strongly skewed when the phases are small. We have therefore determined the actual pointwise coverage by sampling $2 \times 10^4$ independent noise realizations with cosine-valued shots (Fig. 6 and Appendix C). The sampled means and standard deviations agree with the closed-form $\mu_k$ and $\sigma_k$ within the Monte Carlo uncertainty at all evolution times [Figs. 6(a) and 6(b)]. The coverage [Fig. 6(c)] lies between 93.8% and 97.6% for protocol 2, and between 93.9% and 95.8% for protocol 1 at $t_k \lesssim 2.6$. For protocol 1 at $2.7 \lesssim t_k \lesssim 17$, where $\sigma_k$ is so large that $\mu_k \pm 1.96\sigma_k$ extends beyond $\pm 1$ on both sides, the clipped band coincides with the full range $[-1,1]$, so that its coverage is trivially 100% and it carries no information; at the longest times, the coverage returns to 97.5% ($t_k \approx 22$) and 95.3% ($t_k = 30$). Where a calibrated interval is needed, numerical quantiles of the sampled distribution should be used instead, and the curves $\mu_k \pm 1.96\sigma_k$ are best regarded as moment-based bounds. The truncation of the band at $\pm 1$ accounts for the physical bounds of the observable and explains the flat segments of the bounds in Fig. 4.

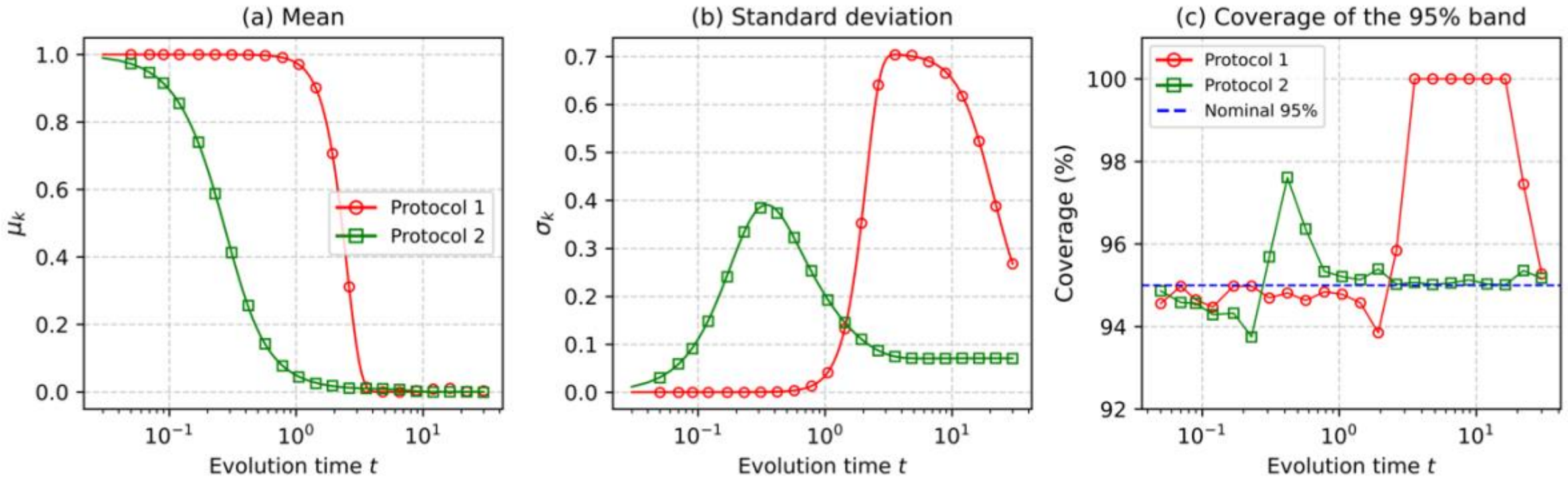

FIG. 6. Validation of the closed-form results for the parameters of Table I. (a) Mean $\mu_k$ and (b) standard deviation $\sigma_k$ of $\langle\sigma_x\rangle_k$: closed-form expressions of Appendix A (lines) and Monte Carlo estimates from $2 \times 10^4$ independent noise realizations (markers), for protocol 1 (red, circles) and protocol 2 (green, squares). (c) Empirical pointwise coverage of $\mu_k \pm 1.96\sigma_k$, clipped to $[-1,1]$; dashed line: nominal 95%. The noise is sampled exactly in the continuum limit (Appendix C), and each shot contributes $\cos\phi$.

For strong dephasing ($q \rightarrow 0$ in the notation of Appendix A), both protocols converge to the same fully dephased limit with $\mathrm{Var}(\langle\sigma_x\rangle_k) \rightarrow \frac{1}{2N}$. In this limit, the accumulated phase in each measurement window becomes large, and the correlations between different spin measurements become negligible. Consequently, the accumulated phase, taken modulo $2\pi$, becomes uniformly distributed on $[0,2\pi)$, yielding $\mu_k \rightarrow 0$ and $\sigma_k^2 \rightarrow \frac{1}{2N}$, since $\mathrm{Var}(\cos\phi) = 1/2$ for a uniformly distributed phase. With projective $\pm 1$ readout, this limit becomes $1/N$ (Appendix C).

# V. DISCUSSION

Our work highlights how the temporal ordering of repeated measurements can qualitatively change the observed decoherence of a quantum system under non-stationary noise. The two protocols examined here are both used in practice—block-wise averaging is the usual way of recording a Ramsey curve, whereas interleaved or repeated acquisition is used to expose and track drift [48, 49]—yet they produce distinct dephasing curves and envelopes even when the total number of shots and the set of evolution times are identical. This dependence on the measurement order arises because all shots sample a single noise trajectory: each measurement interval probes a different segment of it, so that outcomes at different times are statistically correlated through the shared noise history. For Brownian noise, the non-stationarity has the additional consequence that even the expected polarization depends on the measurement order (Sec. IV A).

These results are also relevant for choosing a measurement protocol in experiments in which only a single noise realization is available. The two protocols retain different information: in protocol 1, each average reflects the local drift during one block, whereas in protocol 2, each average combines shots taken across the whole run. The closed-form $\mu_k$ and $\sigma_k^2$ depend on $D$, $\tau$, $N$, and $M$ and could serve as the starting point of an estimator of $D$ from a single realization. They also indicate where such information resides. In protocol 2, $\mu_k$ depends on $D$ mainly through $DLt_k^2$, with $L = \tau M(M + 1)/2$ the duration of one sweep, so that the informative evolution times are $t_k \lesssim (DL)^{-1/2} \approx 2$; in protocol 1, the mean carries information on $D$ mainly for $t_k \lesssim (2\tau/DN)^{1/4} \approx 2.5$ (values for the parameters of Table I). Constructing such an estimator, which must account for the correlations between the averages at different evolution times, and testing it on simulated data are left for future work.

Several limitations and open questions remain. First, the $95\%$ prediction band relies on a Gaussian approximation, which is less accurate at short evolution times, where the shots are strongly correlated and the distribution of the averaged polarization is skewed by the bound $\cos\phi \leq 1$. Apart from the range in which the clipped band of protocol 1 covers $[-1,1]$, its coverage deviates from 95% by less than 3 percentage points in our simulations [Fig. 6(c)]; numerical quantiles or a more complete description of the distribution (e.g., via higher-order cumulants) would give calibrated intervals, although closed-form expressions may not be available. Second, our model considers a single spin under a scalar Brownian magnetic field. A spin carried by a diffusing particle, however, generally moves and rotates in three dimensions, with possibly anisotropic diffusion, and motions along different directions may couple [32, 33]; it remains unclear to what extent reliable information can be extracted from a single noise realization in this case. Third, we assumed instantaneous readout and re-initialization. The closed-form results of Appendix A describe each shot by $\cos\phi$ rather than by a projective $\pm 1$ outcome, which is used in Figs. 2–5. A finite dead time would shift the start times of the shots and thereby change $\mu_k$ and $\sigma_k^2$ through Eq. (A2), whereas projective outcomes leave $\mu_k$ unchanged and add $\frac{1}{N^2}\sum_i \mathbb{E}[\sin^2\phi_i]$ to $\sigma_k^2$, so that $\sigma_k^2 \to 1/N$ instead of $1/(2N)$ in the fully dephased limit (Appendix C and Fig. 7). Finally, the analysis is restricted to free evolution under the two measurement protocols considered here; spin-echo and dynamical-decoupling sequences [44, 45] and a randomized measurement order are not covered.

# VI. CONCLUSION

We have analyzed the dephasing of a spin-1/2 particle under Brownian magnetic noise, comparing two common measurement protocols: block-by-time and interleaved-by-iteration. Due to the non-stationary nature of Brownian noise, these two protocols yield distinct dephasing curves even for the same set of evolution times and the same total number of shots. For our simulation parameters, protocol 1, which measures all shots at each evolution time consecutively, preserves the local drift and therefore decays more slowly, whereas protocol 2 samples the drift at many different times and leads to a faster decay of the mean polarization with smaller fluctuations. For protocol 1, a heuristic estimate gives the scale of the oscillations and its dependence on the noise and measurement parameters.

Beyond this qualitative effect, we derived closed-form expressions for the mean polarization and its variance under both protocols and used them to construct a pointwise $95\%$ prediction band, whose coverage we determined numerically, as a function of the noise diffusion rate $D$, the evolution-time step $\tau$, the number of repeated shots $N$, and the number of evolution times $M$. The measurement order is thus a design parameter of the experiment.

# APPENDIX A: DERIVATIONS FOR THE TWO MEASUREMENT PROTOCOLS

## 1. Covariance of the integrated Brownian noise

Let $B_s \equiv \delta\omega(s)$ denote the Brownian frequency noise with diffusion coefficient $D$ and $B_0 = 0$ (i.e., $\delta\omega(0) = 0$; here $B$ denotes the frequency noise, not the magnetic field $B_0 + \delta B$ of Sec. III). Its covariance is [46]

$$\mathbb{E}[B_s B_u] = 2D\min(s, u). \tag{A1}$$

For a measurement window $[a, a+T]$, the accumulated phase $X = \int_a^{a+T} B_s \, ds$ is a linear functional of a Gaussian process and is therefore Gaussian with zero mean. Using Eq. (A1),

$$\begin{aligned} \mathrm{Var}\left(\int_a^{a+T} B_s \, ds\right) &= \int_a^{a+T} \int_a^{a+T} 2D\min(s, u) \, ds \, du \\ &= 2D\left(aT^2 + \frac{T^3}{3}\right). \end{aligned} \tag{A2}$$

For two non-overlapping windows $[a, a+T]$ and $[b, b+T]$ with $b \geq a+T$, every $s$ in the first window is smaller than every $u$ in the second, so that

$$\mathrm{Cov}\left(\int_a^{a+T} B_s \, ds, \int_b^{b+T} B_u \, du\right) = 2D\,T \int_a^{a+T} s \, ds = 2D\,T^2\left(a + \frac{T}{2}\right). \tag{A3}$$

The case $a = 0$ of Eq. (A2), $\mathrm{Var} = 2DT^3/3$, also gives the variance of the phase fluctuation about the drift used in Sec. IV B, because the increments $B_{a+s} - B_a$ of Brownian motion have the same statistics as $B_s$. Finally, for a zero-mean Gaussian variable $X$, $\mathbb{E}[\cos X] = \exp[-\mathrm{Var}(X)/2]$.

## 2. Measurement protocol 1

For the evolution time $t_k$, the measured quantity is the random variable

$$\langle \sigma_x \rangle_k = \frac{1}{N} \sum_{i=0}^{N-1} \cos\left( \int_{a_{i,k}}^{a_{i,k}+k\tau} B_s \, ds \right), \tag{A4}$$

where $a_{i,k} = k\tau \left[ \frac{N(k-1)}{2} + i \right]$ for $i = 0,1, \ldots, N-1$.

We first calculate the expectation of $\langle \sigma_x \rangle_k$. The random variable $X_{i,k} = \int_{a_{i,k}}^{a_{i,k}+k\tau} B_s \, ds$ is Gaussian with zero mean. From Eq. (A2) with $a = a_{i,k}$ and $T = k\tau$, its variance is

$$\begin{aligned} \mathrm{Var}(X_{i,k}) &= 2D \left[ a_{i,k}(k\tau)^2 + \frac{(k\tau)^3}{3} \right] \\ &= 2D(k\tau)^3 \left( \frac{N(k-1)}{2} + i + \frac{1}{3} \right). \end{aligned} \tag{A5}$$

Then,

$$\begin{aligned} \mathbb{E}[\cos(X_{i,k})] &= \exp\left( -\frac{1}{2} \mathrm{Var}(X_{i,k}) \right) \\ &= \exp\left[ -D(k\tau)^3 \left( \frac{N(k-1)}{2} + i + \frac{1}{3} \right) \right], \end{aligned} \tag{A6}$$

and the expectation of the spin dephasing is

$$\begin{aligned} \mathbb{E}[\langle \sigma_x \rangle_k] &= \frac{K_k}{N} \sum_{i=0}^{N-1} q^i \\ &= \frac{K_k}{N} \cdot \frac{1 - q^N}{1 - q}, \quad \text{if } D > 0, \end{aligned} \tag{A7}$$

where

$$q = e^{-D(k\tau)^3}, \tag{A8}$$

$$K_k = q^{[N(k-1)/2+1/3]}. \tag{A9}$$

We then calculate the variance of $\langle \sigma_x \rangle_k$. The variance is given by

$$\mathrm{Var}(\langle \sigma_x \rangle_k) = \mathbb{E}[(\langle \sigma_x \rangle_k)^2] - (\mathbb{E}[\langle \sigma_x \rangle_k])^2, \tag{A10}$$

where

$$\mathbb{E}[(\langle\sigma_x\rangle_k)^2] = \frac{1}{N^2}\sum_{i=0}^{N-1}\sum_{j=0}^{N-1}\mathbb{E}\left[\cos(X_{i,k})\cos(X_{j,k})\right]. \tag{A11}$$

Since $X_{i,k}$ and $X_{j,k}$ are jointly Gaussian random variables with zero mean, the joint expectation is

$$\begin{aligned}\mathbb{E}[\cos(X_{i,k})\cos(X_{j,k})] &= \frac{1}{2}\left[\exp\left(-\frac{1}{2}\mathrm{Var}(X_{i,k}+X_{j,k})\right)\right.\\ &\quad\left.+\exp\left(-\frac{1}{2}\mathrm{Var}(X_{i,k}-X_{j,k})\right)\right],\end{aligned} \tag{A12}$$

where, from Eq. (A3) with $a = a_{\min(i,j),k}$ and $T = k\tau$, the covariance is

$$\mathrm{Cov}(X_{i,k},X_{j,k}) = \begin{cases}\mathrm{Var}(X_{i,k}), & i = j,\\ 2D(k\tau)^3\left[\dfrac{N(k-1)}{2}+\min(i,j)+\dfrac{1}{2}\right], & i \neq j.\end{cases} \tag{A13}$$

For simplicity, we denote the variance $\mathrm{Var}(X_{i,k})$, $\mathrm{Var}(X_{j,k})$, and the covariance $\mathrm{Cov}(X_{i,k},X_{j,k})$ by $v_{ik}$, $v_{jk}$, and $c_{ijk}$, respectively. Thus,

$$\begin{aligned}\mathbb{E}[(\langle\sigma_x\rangle_k)^2] &= \frac{1}{N^2}\sum_{i=0}^{N-1}\sum_{j=0}^{N-1}\frac{1}{2}\left[\exp\left(-\frac{1}{2}(v_{ik}+v_{jk}+2c_{ijk})\right)\right.\\ &\quad\left.+\exp\left(-\frac{1}{2}(v_{ik}+v_{jk}-2c_{ijk})\right)\right].\end{aligned} \tag{A14}$$

For the diagonal part ($i = j$),

$$\sum_{i=0}^{N-1}\frac{1}{2}\left(1+q^{2N(k-1)+4i+4/3}\right) = \frac{N}{2}+\frac{1}{2}q^{2N(k-1)+4/3}\frac{1-q^{4N}}{1-q^4}. \tag{A15}$$

For the off-diagonal part, we consider $i < j$ and double the result due to symmetry. For $i < j$, the off-diagonal contribution is

$$\begin{aligned}&\sum_{i=0}^{N-2}\sum_{j=i+1}^{N-1}\left(q^{2N(k-1)+3i+j+5/3}+q^{j-i-1/3}\right)\\ &= \frac{q^{2N(k-1)+8/3}}{1-q}\left(\frac{1-q^{4(N-1)}}{1-q^4}-q^{N-1}\frac{1-q^{3(N-1)}}{1-q^3}\right)\\ &\quad+\frac{q^{2/3}}{1-q}\left(N-1-q\frac{1-q^{N-1}}{1-q}\right).\end{aligned} \tag{A16}$$

The variance of the measured $\langle\sigma_x\rangle_k$ is therefore

$$
\begin{aligned}
&\text{Var}(\langle\sigma_x\rangle_k) \\
=\ &\frac{1}{N^2}\left[\frac{N}{2} + \frac{1}{2} q^{2N(k-1)+4/3} \frac{1-q^{4N}}{1-q^4}\right. \\
&+ \frac{q^{2N(k-1)+8/3}}{1-q}\left(\frac{1-q^{4(N-1)}}{1-q^4} - q^{N-1}\frac{1-q^{3(N-1)}}{1-q^3}\right) \\
&\left.+ \frac{q^{2/3}}{1-q}\left(N-1-q\frac{1-q^{N-1}}{1-q}\right)\right] \\
&- \frac{q^{N(k-1)+2/3}}{N^2}\left(\frac{1-q^N}{1-q}\right)^2,
\end{aligned}
\tag{A17}
$$

where $q = \exp[-D(k\tau)^3]$. In the limit of $q^{kN} \to 1_-$, the variance is approximately zero; in the limit of $q \to 0$, $\text{Var}(\langle\sigma_x\rangle_k) \to \frac{1}{2N}$.

## 3. Measurement protocol 2

For the evolution time $t_k$, the measured quantity is

$$
\langle\sigma_x\rangle_k = \frac{1}{N}\sum_{i=0}^{N-1} \cos\left(\int_{a_{i,k}}^{a_{i,k}+k\tau} B_s\ ds\right),
\tag{A18}
$$

where $a_{i,k} = \tau\left[\frac{M(M+1)}{2} i + \frac{k(k-1)}{2}\right]$ for $i = 0,1,\ldots,N-1$, and $k = 1,2,\ldots,M$.

The random variable $X_{i,k} = \int_{a_{i,k}}^{a_{i,k}+k\tau} B_s\ ds$ is Gaussian with zero mean. From Eq. (A2), its variance is

$$
\begin{aligned}
\text{Var}(X_{i,k}) &= 2D\left[a_{i,k}(k\tau)^2 + \frac{(k\tau)^3}{3}\right] \\
&= 2D(k\tau)^3\left(\frac{M(M+1)}{2k} i + \frac{k-1}{2} + \frac{1}{3}\right).
\end{aligned}
\tag{A19}
$$

Thus,

$$
\begin{aligned}
\mathbb{E}[\cos(X_{i,k})] &= \exp\left(-\frac{1}{2}\text{Var}(X_{i,k})\right) \\
&= r^i q^{k/2-1/6},
\end{aligned}
\tag{A20}
$$

where $q = e^{-D(k\tau)^3}$ and $r = e^{-D\tau^3 k^2 M(M+1)/2}$.

The expectation of the spin dephasing is

$$
\begin{aligned}
\mathbb{E}[\langle\sigma_x\rangle_k] &= \frac{1}{N} q^{k/2-1/6} \sum_{i=0}^{N-1} r^i \\
&= \frac{1}{N} q^{k/2-1/6} \cdot \frac{1-r^N}{1-r}, \quad \text{if } r \neq 1.
\end{aligned}
\tag{A21}
$$

For the variance $\mathrm{Var}(\langle\sigma_x\rangle_k) = \mathbb{E}[(\langle\sigma_x\rangle_k)^2] - (\mathbb{E}[\langle\sigma_x\rangle_k])^2$, the covariances again follow from Eq. (A3), and we obtain

$$
\begin{aligned}
&\mathrm{Var}(\langle\sigma_x\rangle_k) \\
={}& \frac{1}{N^2}\left[\frac{N}{2} + \frac{1}{2} q^{2k-2/3}\,\frac{1-r^{4N}}{1-r^4}\right. \\
&+ \frac{q^{2k-1/3}\,r}{1-r}\left(\frac{1-r^{4(N-1)}}{1-r^4} - r^{N-1}\,\frac{1-r^{3(N-1)}}{1-r^3}\right) \\
&\left.+ \frac{q^{-1/3}r}{1-r}\left(N-1-\frac{r(1-r^{N-1})}{1-r}\right)\right] \\
&- \frac{q^{k-1/3}}{N^2}\left(\frac{1-r^N}{1-r}\right)^2 .
\end{aligned}
\tag{A22}
$$

In the limit of strong dephasing ($q \to 0$), $\mathrm{Var}(\langle\sigma_x\rangle_k) \to \frac{1}{2N}$. In the limit of weak dephasing ($q \to 1_-, r \to 1_-$), the variance approaches zero. All expressions in this appendix assume $D > 0$, i.e., $q, r < 1$; for $D = 0$, $\mu_k = 1$ and $\sigma_k^2 = 0$. When $q$ or $r$ is close to 1, the differences in Eqs. (A7), (A17), (A21), and (A22) should be evaluated with `expm1`-type functions or by direct summation to avoid loss of precision.

## APPENDIX B: SIMULATION VARIABLES

Table I lists the parameters used to simulate the Brownian noise and the two measurement protocols.

TABLE I. Parameters used in the numerical simulation

| Parameter | Symbol | Value |
| --- | --- | --- |
| Number of repeated measurements | $N$ | 100 |
| Number of evolution times | $M$ | 3000 |
| Diffusion coefficient | $D$ | $5 \times 10^{-6}$ |
| Evolution-time step | $\tau$ | 0.01 |

## APPENDIX C: NUMERICAL VALIDATION AND PROJECTIVE READOUT

To validate the closed-form results of Appendix A, we sampled continuum Brownian frequency noise exactly. For a shot window $[a, a+t]$, the increment $\delta\omega(a+t) - \delta\omega(a)$ and the integral $\int_a^{a+t}[\delta\omega(s) - \delta\omega(a)]\,ds$ are jointly Gaussian with variances $2Dt$ and $2Dt^3/3$ and covariance $Dt^2$; together with free diffusion of $\delta\omega$ over any gap between shots, this generates the accumulated phases of all shots without discretization error. Figure 6 compares $\mu_k$ and $\sigma_k$ estimated from $2 \times 10^4$ independent realizations with Eqs. (A7), (A17), (A21), and (A22) for the parameters of Table I; all deviations are below three standard errors of the Monte Carlo estimates. We also checked the discrete random walk of Sec. II B, with the phase accumulated as a sum over time steps: for $\Delta t/\tau = 1$ and $0.1$ (and $0.01$ at $t_k = 0.5$), the mean and variance of the protocol-1 average at $t_k = 0.5$ and $t_k = 2$ agree with the continuum results within the Monte Carlo uncertainty (3000–4000 realizations; standard errors of about 4–6% for $\sigma_k^2$). The random walk is therefore an adequate discretization of Brownian noise for the parameters used here.

If each shot yields a projective outcome $s_i = \pm 1$ with $\mathbb{E}[s_i \mid \phi_i] = \cos\phi_i$, the outcomes are conditionally independent given the phases. The mean polarization $\mu_k$ is then unchanged, and the variance acquires the additional term $N^{-2}\sum_i \mathbb{E}\,[\sin^2\phi_i] = N^{-2}\sum_i \left[1 - \exp\left(-2\,\mathrm{Var}\,X_{i,k}\right)\right]/2$, so that $\sigma_k^2 \to 1/N$ instead of $1/(2N)$ in the fully dephased limit. Figure 7 shows one noise realization per protocol, read out both as $\cos\phi$ and as $\pm 1$ outcomes of the same phases, together with the corresponding pointwise bands. Projection noise mainly affects protocol 2, whose cosine-valued fluctuations are already as small as $(2N)^{-1/2}$ at long times; in protocol 1, the drift-induced fluctuations are much larger than the projection noise over the plotted range.

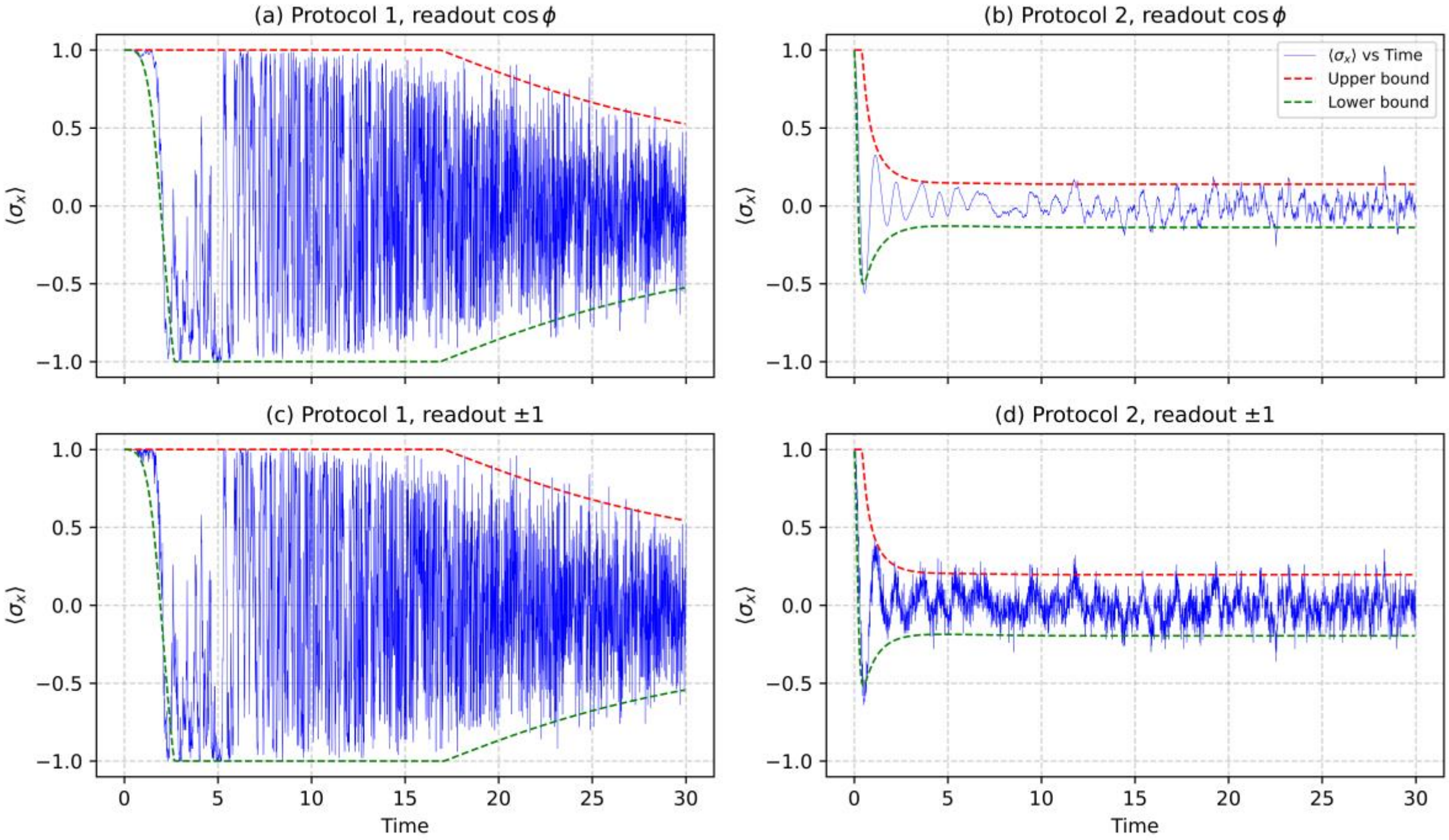

FIG. 7. One noise realization per protocol for the parameters of Table I, recorded as cosine-valued shots [(a) protocol 1, (b) protocol 2] and as projective $\pm 1$ outcomes of the same phases [(c) protocol 1, (d) protocol 2]. Dashed lines: pointwise bands $\mu_k \pm 1.96\sigma_k$, clipped to $[-1,1]$, with $\sigma_k^2$ including the projection-noise term in (c) and (d). Simulated by exact sampling of continuum Brownian noise (Appendix C).